\documentclass[10pt,conference]{IEEEtran}
\IEEEoverridecommandlockouts
\usepackage{cite}
\usepackage{float}
\usepackage{amsmath,amssymb,amsfonts}
\usepackage{graphicx, enumitem}
\usepackage{textcomp}
\usepackage[ruled,vlined,linesnumbered]{algorithm2e}
\usepackage[table,dvipsnames]{xcolor}
\usepackage{tikz}
\usepackage{bm}
\usepackage{color,soul}
\usepackage{makecell}
\usepackage{booktabs}
\usepackage{multirow}
\usepackage{url}
\usepackage{subfigure}
\usepackage{tikz}
\usepackage{listings}
\usepackage{xcolor}
\usepackage[none]{hyphenat}
\SetKwIF{If}{ElseIf}{Else}{if}{}{else if}{else}{end if}%
 
\setlist[itemize]{leftmargin=4mm}

\newcolumntype{L}[1]{>{\raggedright\let\newline\\\arraybackslash\hspace{0pt}}m{#1}}
\newcolumntype{C}[1]{>{\centering\let\newline\\\arraybackslash\hspace{0pt}}m{#1}}
\newcolumntype{R}[1]{>{\raggedleft\let\newline\\\arraybackslash\hspace{0pt}}m{#1}} 

\def\BibTeX{{\rm B\kern-.05em{\sc i\kern-.025em b}\kern-.08em
    T\kern-.1667em\lower.7ex\hbox{E}\kern-.125emX}}

\expandafter\def\expandafter\normalsize\expandafter{%
    \normalsize%
    \setlength\abovedisplayskip{4pt}%
    \setlength\belowdisplayskip{4pt}%
}

\begin{document}

\title{Quantum‑Enhanced Packing of Industrial Hardware Orders: A Real Case Study
	{}
	\thanks{This work was supported by Telefónica.}
}

\author{
	\IEEEauthorblockN{Eneko Osaba\IEEEauthorrefmark{2},
        Alma M. Ortuño\IEEEauthorrefmark{5},
        Alberto Calvo\IEEEauthorrefmark{3},
        Daniel Guisado\IEEEauthorrefmark{4}, and
        Esther Villar-Rodriguez\IEEEauthorrefmark{2}
        }
	\IEEEauthorblockA{\IEEEauthorrefmark{2}TECNALIA, Basque Research and Technology Alliance (BRTA), 48160 Derio., Spain}
    \IEEEauthorblockA{\IEEEauthorrefmark{5}Telefónica España SA, Ronda de la Comunicación s/n, 28050 Madrid, Spain}
    \IEEEauthorblockA{\IEEEauthorrefmark{3}QCentroid, Gran Vía Don Diego López de Haro 1, 48001 Bilbao, Spain}
    \IEEEauthorblockA{\IEEEauthorrefmark{4}Würth España, S.A. Pol. Ind. Riera de Caldes, Carrer Joiers 21, 08184 Palau-solità i Plegamans, Spain}}
\maketitle

\IEEEpubidadjcol	

\begin{abstract}
This work presents QUANTUM-BOX, a hybrid quantum‑classical approach to solve the Three‑Dimensional Bin Packing Problem in a real industrial scenario involving Würth, a supplier of fastening and assembly materials. Customer orders contain heterogeneous items, and the goal of the problem is to minimize the \texttt{volume\_to\_street} metric by reducing both the number and size of boxes used. Unlike standard settings in quantum related literature, the number of required containers is unknown, so an iterative algorithm has been implemented that estimates the needed volume and packs items while favoring smaller boxes. Constraints such as non‑rotatable liquid products are enforced. The method has been benchmarked on 1407 real orders using QCentroid’s Quantum-as-a-Service platform, showing strong improvements in packing efficiency (e.g., reduction of \texttt{volume\_to\_street} and number of boxes) compared to the current production baseline, although limitations remain in execution time and scalability.
\end{abstract}

\section{Introduction}\label{sec:intro}

Three‑dimensional packing is a key optimization task in industrial logistics, directly impacting transportation costs, warehouse throughput, and sustainability. In practice, packing decisions must respect operational constraints (e.g., weight limits and handling rules) while producing compact shipments. Würth, a major distributor of fastening and assembly materials, faces this challenge when packing heterogeneous online orders (e.g., screws, drills, abrasives) into shipping boxes.

This work addresses a real Würth case where the objective is to minimize the internal KPI \texttt{volume\_to\_street}, defined as the total volume of the shipping boxes used to fulfill an order. Unlike many academic bin packing studies \cite{bozhedarov2024quantum,deleplanque2025optimizing}, the number of boxes is not known beforehand, requiring the system to decide both the number and type of boxes. To this end, we propose QUANTUM‑BOX, an iterative hybrid method that estimates the required capacity and searches for feasible packing configurations while favoring smaller box typologies.

In the NISQ era, practical quantum computing in industry is typically achieved via hybrid quantum–classical solvers \cite{phillipson2023classification}. QUANTUM‑BOX follows this paradigm by formulating Würth’s Three‑Dimensional Bin Packing Problem (3dBPP) as a Constrained Quadratic Model (CQM) and solving it using D‑Wave’s LeapHybridCQM \cite{dwave_cqm_whitepaper}, orchestrated through QCentroid’s Quantum-as-a-Service (QaaS) platform to enable systematic experimentation and reproducible comparisons.



\section{Industrial Problem Setting}\label{sec:method}

In this section we summarize the industrial context of the problem, including order composition, available box typologies, and the objective and operational constraints considered.

\textit{Orders and items}. Each order is composed of packaged units (Würth internal packaging units), each represented as a rectangular cuboid with associated dimensions and weight. The optimization input specifies the packaging units used for each order line, including item-specific handling attributes such as whether a package can be rotated or must preserve a fixed orientation (e.g., liquid-containing items).

\textit{Available shipping boxes}. Würth’s operational packing process considers three shipping box typologies: small, medium, and large, which mainly differ in height while sharing base dimensions and maximum admissible weight.

\textit{Objective and constraints.} The primary objective is to minimize the aforementioned \texttt{volume\_to\_street}. The method enforces key real-world constraints, including maximum weight per box and orientation restrictions, notably forbidding rotation for liquid-containing packages, in addition to standard non-overlap and container boundary feasibility constraints. Due to space limitations, the full mathematical formulation—including decision variables, objective function terms, and constraint definitions—is not included in this paper. Interested readers are referred to previous work for more details \cite{v2023hybrid}.

\section{Hybrid Quantum–Classical Method}\label{sec:method}
\begin{figure}[t]
\centering
\includegraphics[width=0.87\columnwidth]{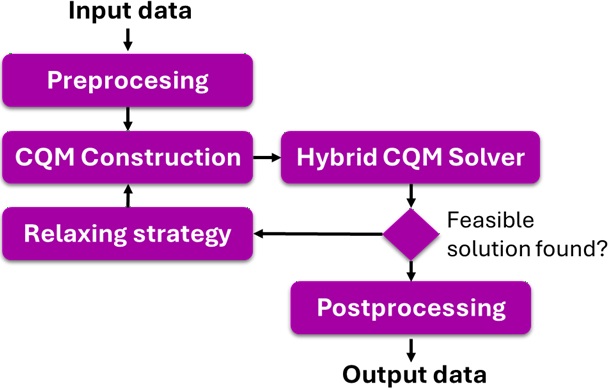}
\caption{Overview of the QUANTUM-BOX workflow.}
\label{fig:workflow}
\end{figure}

QUANTUM-BOX models the 3dBPP as a CQM, enabling mixed variable types (binary, integer and continuous) and native constraints without manual penalty tuning, improving robustness compared to QUBO-style approaches. The resulting CQM is solved using D‑Wave’s LeapHybridCQM, a hybrid algorithm that combines classical search with quantum annealing queries executed on D‑Wave hardware (Advantage2) within an asynchronous exploration–refinement workflow. Readers interested in the underlying LeapHybridCQM solver are referred to \cite{dwave_cqm_whitepaper}. Figure~\ref{fig:workflow} summarizes the overall workflow of the proposed method, from input preprocessing to CQM construction, hybrid solving, and postprocessing of the final packing solution. 

A central contribution of QUANTUM‑BOX lies in its iterative strategy to handle the unknown number of shipping boxes, a setting that is rarely addressed in the quantum optimization literature. Instead of assuming a fixed container count, the method dynamically explores feasible configurations by progressively adapting the box selection. In particular, the strategy operates as follows:

\begin{itemize}
\item An initial box configuration is estimated from the total order volume, prioritizing smaller box typologies.
\item If no feasible solution is found, the configuration is relaxed by escalating the box type (small to medium to large).
\item If infeasibility persists once all boxes are already large, the algorithm increases the total number of boxes and retries until feasibility is achieved or a predefined iteration limit is reached (set to 10 in this work).
\end{itemize}

\section{Benchmarking on Real Orders}\label{sec:exp}

Another major contribution of this research is the deployment of QUANTUM‑BOX within QCentroid’s QaaS platform, which brings the proposed solver beyond a laboratory-level prototype and closer to a production-oriented environment. This deployment enables remote execution, metric collection, and direct comparison against Würth’s production baseline. Moreover, QCentroid’s orchestration capabilities make it possible to conduct real-world benchmarking at industrial scale, supporting systematic experimentation on more than 1400 real customer orders. This large-scale evaluation pipeline constitutes a key asset of our work, demonstrating how hybrid quantum optimization can be assessed under realistic operational conditions.

Table \ref{tab:comparison} presents a detailed comparison between the current Würth production baseline and the proposed QUANTUM-BOX approach. The baseline corresponds to the classical solution currently deployed in production, ensuring a realistic and industrially relevant point of reference.

From a packing-quality perspective, the obtained results are highly promising. QUANTUM-BOX achieves a substantial reduction in the main optimization metric, \texttt{volume\_to\_street}, decreasing the average shipped volume from 80.1 m$^3$ to 59.68 m$^3$. This improvement is aligned with the design of the method, which explicitly prioritizes minimizing both the number and size of the employed boxes. In this regard, the average number of boxes per order is reduced from 2.07 to 1.71, while the average utilization of each box increases from 59.8\% to 62.4\%. Additionally, the average volume per order is also reduced, confirming a more compact packing configuration.

\begin{table}[t]
\centering
\caption{Comparison between Würth baseline and QUANTUM-BOX}
\resizebox{\columnwidth}{!}{
\begin{tabular}{lcc}
\hline
\textbf{Metric} & \textbf{Baseline} & \textbf{QUANTUM-BOX} \\
\hline
Successful executions & 1407 / 1407 & 1296 / 1407 \\
Average volume\_to\_street (m$^3$) & 80.1 & 59.6 \\
Average volume per order (L) & 56.9 & 46.1 \\
Boxes per order & 2.07 & 1.71 \\
Average box utilization (\%) & 59.8 & 62.4 \\
\hline
\end{tabular}
}
\label{tab:comparison}
\end{table}

These results indicate that QUANTUM-BOX is capable of generating more efficient packing solutions, simultaneously reducing shipping volume, minimizing the number of boxes, and improving box filling ratios. From an operational standpoint, such improvements may translate into reduced logistics costs and lower environmental impact.

Nevertheless, despite the encouraging results in terms of solution quality, the proposed approach is not yet ready for production deployment. First, 111 out of the 1407 evaluated orders could not be successfully processed by QUANTUM-BOX, mainly due to either insufficient time limits of LeapHybridCQM or instance complexity exceeding the solver capacity (currently limited to 100000 constraints). These cases correspond to particularly complex instances of the problem.

Second, execution times of QUANTUM-BOX are significantly higher than those of the classical baseline. This issue is consistent with the current state of hybrid quantum–classical optimization, where latency and computational overhead remain major barriers to large-scale industrial adoption \cite{phillipson2023classification}.

These limitations define clear directions for future work, including improving scalability, reducing execution times, and enhancing solver configurations to increase the percentage of successfully processed orders. Despite these challenges, the observed gains in packing efficiency reinforce the potential of hybrid quantum–classical approaches in real-world logistics optimization problems.

\bibliographystyle{IEEEtran}
\bibliography{IEEEexample}
\end{document}